\documentclass[a4paper,10pt,reqno,twocolumn]{article}
\usepackage{authblk}
\usepackage[margin=0.75in]{geometry}
\usepackage{graphicx}
\graphicspath{{./}{../}}

\usepackage{xcolor}
\usepackage{tikz}
\usepackage{amsmath}
\usepackage[english]{babel}
\usetikzlibrary{arrows.meta,calc}
\newcommand{\parallelvec}[6]{\begin{scope}[
    shift={(#2)},
    x={($ (#3)-(#2) $)},
    y={($ (#2)!1!90:(#3) - (#2) $)}
]
    \draw[#1] (#4,#6) -- (#5,#6);
\end{scope}
}

\title{Oscillations in the pressurized soft-body droplet model}
\author[1]{Szymon Kaczmarczyk}
\author[1,2,3]{Maciej Matyka}
\affil[1]{{Institute of Theoretical Physics, Faculty of Physics and Astronomy, University of Wrocław, {pl. M. Borna 9}, Wrocław, 50-204, Poland}}
\affil[2]{{Scientific Computing Lab, Jožef Stefan Institute, Jamova cesta 39, Ljubljana, 1000, Slovenia}}
\affil[3]{{Corresponding author: maciej.matyka@uwr.edu.pl}}

\date{10 November 2026}
\AtBeginDocument{}
\begin{document}
\maketitle
\begin{abstract}
In that paper, we aim at a numerical study of mode-separated oscillations of an incompressible fluid droplet. We develop a new model based on a discrete, elastic mesh. We use a linear equation of state to link pressure and volume for incompressibility. First, we verify the model using the static Laplace’s law. Then, we study the dynamic oscillations of an altered droplet. We separate the results into consecutive oscillation modes and demonstrate the regimes in which the proposed model reproduces the experiment. We discuss its features and deviations from theory and experiments, and provide an outlook discussion of how it can be improved in the future.
\end{abstract}
\section{Introduction}

Liquid droplets are one of the most beautiful physical objects observed in physics, engineering and medicine\cite{Harlow67, Josserand03}.
Their dynamics is controlled by surface tension and capillary forces. Droplets encounter so-called free-surface oscillations, which are of a profound importance in practical applications: liquid atomisation \cite{park2022}, inkjet printing \cite{lohse2022}, medical diagnostics \cite{kaushik2018}, and the transport of biological substances \cite{holler2018}. However, direct experimental studies of droplets are often hampered by small spatial and temporal scales, problems with control, sensitivity to boundary conditions, and the difficulties in precise measurements of the surface deformations \cite{furbank2004}. The current leading methods for numerical modelling of droplets include the Volume of Fluid methods \cite{hirt1981,scardovelli1999}, the Level Set methods \cite{osher1988, Garcia25} and Smoothed Particle Hydrodynamics \cite{gingold1977, liu2010, Sigalotti25}. A common feature of all three methods is that they model the entire volume of the fluid, which is often highly desirable but also increases the computational cost and is complicated to control. 

The central hypothesis of our work is that, to a certain degree, the droplet dynamics is caused primarily by the surface tension forces. Thus, we suggest to model the physical phenomena occurring within an incompressible liquid drop using a discrete membrane with elastic forces acting on the surface mesh with a volume-preserving pressure modeled using an equation of state. 

Related surface-based models have been used in computer graphics \cite{Nixon02,Matyka03}. In particular \cite{Matyka03} combined a mass-spring surface with pressure determined from the ideal gas law, without solving bulk fluid flow. In \cite{Nixon02} the Navier-Stokes equations are used to model a compressible fluid enclosed by an elastic surface for computer animation. In cellular mechanics \cite{Fedosov2010RBC} combined membrane elasticity and bending with explicit internal and external fluids. The present model omits these bulk fluids and assigns the droplet mass entirely to the surface vertices.

Similar membrane-based model was previously suggested by us for an investigation of pushing of a liquid droplet through porous medium \cite{Matyka22}. It was not, however, verified in terms of physical accuracy. Thus, in that paper we define, describe and implement the full model from scratch with physics of droplet as the main objective. We show that the model is reproducing both, the Laplace’s law\cite{Landau} as well as Lamb theory of oscillations with damping \cite{Lamb_1995} with comparison to experiment\cite{kowalewski1991}. 

\section{The Membrane Droplet Model}
Our droplet model consists of an elastic membrane build of surface material points interacting with one another through elastic spring connections. The motion of them is constrained by the pressure forces. The pressure is directly determined by the equation of state.

\begin{figure}[!h]
\centering
\includegraphics[width=0.3\linewidth]{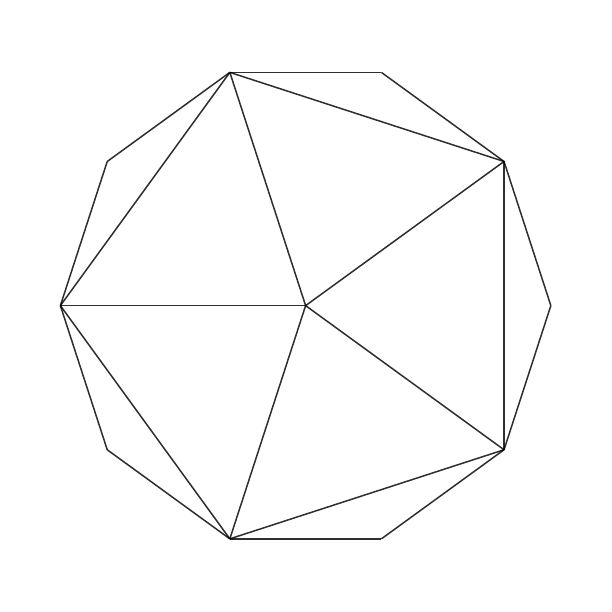}
\includegraphics[width=0.3\linewidth]{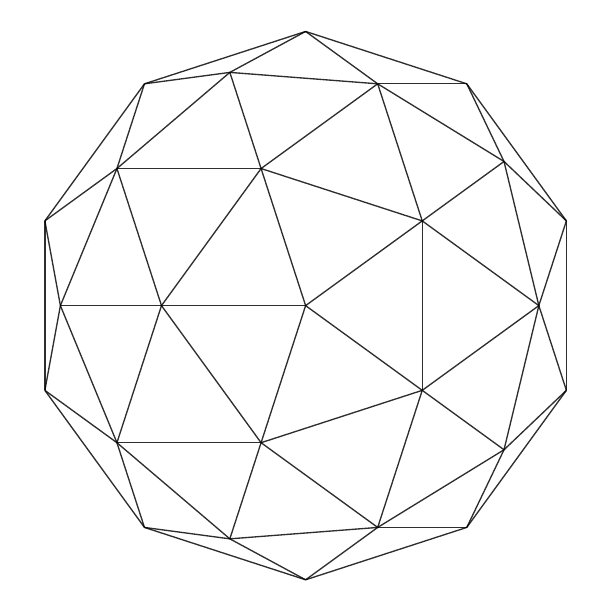}
\includegraphics[width=0.3\linewidth]{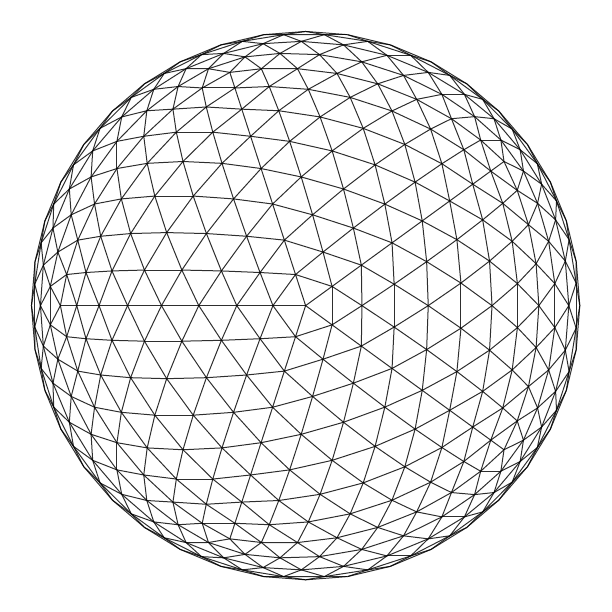}
\caption{Geometry of the droplet surface is generated by subdividing the 20-face icosahedron (left). As an example levels one (middle) and three (right) are shown. }
\label{fig:icosphere}
\end{figure}

To approximate spherical shape by discrete points on its surface, we used the simple subdivision algorithm: 1) we start with a regular icosahedron with 20 equal, triangular faces, 2) we find a midpoint at each edge, 3) each face is divided into four new faces by connecting three midpoints at edges of that face, 4) continue until desired degree of subdivision is achieved, then return to step two 5) after all subdivisions vertices are projected onto a sphere surface. As an example, the original 20 face icosaherdron subdivided three times using the above algorithm is drawn in the Fig.~\ref{fig:icosphere}.

Next, in order to limit changes in the droplet volume and prevent the elastic membrane from collapsing, we apply the pressure force. In principle we would need to solve Navier--Stokes equations to find pressure distribution in the droplet. Instead, we utilize an equation of state and relate volume with pressure by using linear relation related to dominating effect of the elastic membrane, similarly as it was used i.e. in the study of respiratory systems \cite{Fresnel14}:
\begin{equation}
    p(t)=k_{p} \frac{V_0-V(t)}{V_0},
\end{equation}
where $p$ is the pressure exerted on the grid points, and $V_0$ is the target volume of a droplet of a given radius. Thus, the pressure force acts on each vertex $i$ and is given by 
$\vec{F}^i_p=p\vec{N}_i$,  where $\vec{N}_i$ is the average of the normal vectors of the triangles with vertex $i$, multiplied by their surface areas.
If $V(t)<V_0$, the grid is pushed outwards (inwards if $V(t)>V_0$). 
This relation penalizes changes in the total droplet volume. The coefficient $k_p$ controls the strength of this constraint and allows for volume changes. The pressure is uniform and does not represent the spatial pressure field or internal liquid flow. 

Elastic forces, resulting from interactions with neighboring vertices $w_j$, act on each vertex $w_i$ of the droplet and are computed as
\begin{equation}
    \vec{F}^{ij}_{s}(t)=k_s\left(L^{ij}(t)-L^{ij}_0\right)\vec{e}^{ij},\quad \vec{e}^{ij}=\frac{\vec{x}^j-\vec{x}^i}{|\vec{x}^j-\vec{x}^i|},
\label{springForceEq}
\end{equation}
where $k_s$ is the surface tension calibration coefficient, and $L^{ij}(t)$ is the instantaneous edge length between $w_i$ and $w_j$. The relationship between the surface tension $\sigma$ and the surface elastic force can be derived from the definition of $\sigma$ as the derivative of the surface energy $E_s$ with respect to the surface area $A$ \cite{gennes2013}, which leads to:
\begin{equation}
    \sigma\approx\sqrt{3}k_s(1-\gamma).
\end{equation}

Here, $\gamma$ is the spring rest length divided by the initial edge length. For an initially equilateral mesh under uniform dilation, Eq. (3) and the implemented conversion $k_s=\sigma_{\mathrm{input}}/[\sqrt{3}(\gamma^{-1}-1)]$ give $\sigma\approx\gamma\sigma_{\mathrm{input}}$, where $\sigma_{\mathrm{input}}$ is the prescribed tension. Relaxation may further change the tension, while mesh refinement alone does not remove this offset.

To control damping of oscillations we added a local, edge damping as inspired by the Kelvin–Voigt model \cite{kelvin}. For each pair $(i,j)$ of connected vertices it is defined as:
\begin{equation}
\vec{F}_d^{ij}=-k_d \left( (\vec{v}^i-\vec{v}^j)\cdot \vec{e}^{ij} \right )\vec{e}^{ij},
\end{equation}

where $k_d$ is a phenomenological damping coefficient with units $\mathrm{kg\,s^{-1}}$. The edge damping dissipates energy through relative motion of connected surface vertices, without explicitly resolving viscous dissipation throughout the liquid volume. A general relation between $k_d$ and the dynamic viscosity $\mu$, applicable across oscillation modes, has not been established.

\subsection{Numerical Algorithm}

The total droplet mass is determined from the prescribed liquid density $\rho$ and nominal radius $R$, and distributed equally among the $N$ surface vertices:
\begin{equation}
M=\rho\frac{4\pi R^3}{3},
\end{equation} 
which gives vertex masses equal:
\begin{equation}
m_i=M/N.
\end{equation}
The vertex masses are fixed and calculated using the volume of a sphere of radius $R$. This gives the prescribed total mass, but does not guarantee the correct inertia during shape oscillations. We limit our interpretation to calibrated comparisons of selected oscillations of nearly spherical, isolated droplets, assuming that the surrounding fluid has negligible effect on their motion.

\begin{figure}[!h]
    \centering
    \scalebox{0.6}{%
\begin{tikzpicture}[
    scale=1.0,
    line cap=round,
    line join=round,
    outer/.style={draw=gray!60, line width=1pt, dashed},
    inner/.style={black, line width=2pt},
    vertex/.style={circle, fill=black, inner sep=3pt},
    bluevec/.style={-{Latex[length=10pt,width=9pt]}, blue, line width=2pt},
    redvec/.style={-{Latex[length=10pt,width=9pt]}, red!70!black, line width=2pt},
    greenvec/.style={-{Latex[length=10pt,width=9pt]}, green!45!black, line width=2pt},
    orangevec/.style={-{Latex[length=12pt,width=10pt]}, orange!90!yellow, line width=2pt},
    labblue/.style={blue, font=\bfseries\Large},
    labblack/.style={black, font=\bfseries\Large},
    labred/.style={red!70!black, font=\bfseries\Large},
    labgreen/.style={green!45!black, font=\bfseries\Large},
    laborange/.style={orange!90!yellow, font=\bfseries\Large}
]

\coordinate (C)  at (0,0);

\coordinate (A)  at (-4.6,-0.45);  
\coordinate (B)  at (-1.05, 2.45);  
\coordinate (D)  at (4.35, 1.25);   
\coordinate (E)  at (3.85,-3.25);   
\coordinate (F)  at (-1.85,-4.20);  

\draw[outer] (A) -- (B) -- (D) -- (E) -- (F) -- (A);

\draw[inner] (C) -- (A);
\node[labblack] at ($(A)+(0.4,0.5)$) {$\vec{L}_1$};
\draw[inner] (C) -- (B);
\node[labblack] at ($(B)+(0.4,0.3)$) {$\vec{L}_2$};
\draw[inner] (C) -- (D);
\node[labblack] at ($(D)+(0.4,0.0)$) {$\vec{L}_3$};
\draw[inner] (C) -- (E);
\node[labblack] at ($(E)+(0.4,0.5)$) {$\vec{L}_4$};
\draw[inner] (C) -- (F);
\node[labblack] at ($(F)+(0.6,0.5)$) {$\vec{L}_5$};

\node[vertex] at (C) {};

\draw[greenvec] (C) -- ++(0.35,-2.15);
\node[labgreen, right] at ($(C)+(0.35,-2.15)$) {$\vec{v}$};


\parallelvec{bluevec}{C}{A}{0.25}{0.62}{-0.045}
\node[labblue] at (-2.15,0.35) {$\vec{S}_1$};

\parallelvec{bluevec}{C}{B}{0.25}{0.62}{-0.085}
\node[labblue] at (0.25,1.25) {$\vec{S}_2$};

\parallelvec{bluevec}{C}{D}{0.25}{0.62}{-0.045}
\node[labblue] at (2.30,0.0) {$\vec{S}_3$};

\parallelvec{bluevec}{C}{E}{0.25}{0.62}{-0.045}
\node[labblue] at (1.55,-2.00) {$\vec{S}_4$};

\parallelvec{bluevec}{F}{C}{0.25}{0.62}{0.045}
\node[labblue] at (-1.55,-1.95) {$\vec{S}_5$};

\draw[orangevec] (C) -- ++(0,3.85);
\node[laborange, right] at ($(C)+(0.0,3.15)$) {$\vec{P}$};



\parallelvec{redvec}{C}{A}{0.25}{0.42}{0.045}
\node[labred] at (-1.35,-0.75) {$\vec{D}_1$};

\parallelvec{redvec}{C}{B}{0.25}{0.72}{0.085}
\node[labred] at (-1.05,0.95) {$\vec{D}_2$};

\parallelvec{redvec}{C}{D}{0.25}{0.42}{0.045}
\node[labred] at (1.05,1.05) {$\vec{D}_3$};

\parallelvec{redvec}{E}{C}{0.25}{0.82}{-0.045}
\node[labred] at (1.75,-0.55) {$\vec{D}_4$};

\parallelvec{redvec}{F}{C}{0.24}{0.82}{-0.045}
\node[labred] at (-0.1,-1.55) {$\vec{D}_5$};

\end{tikzpicture}
}    
\caption{Diagram of the forces acting on a mesh vertex\label{fig:forces}.}
\end{figure}
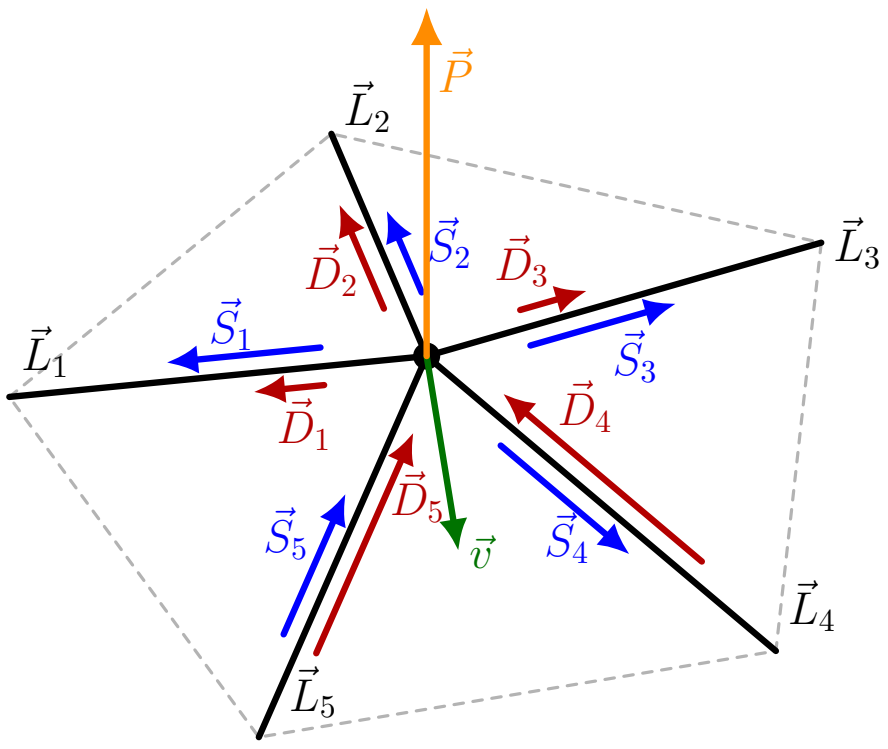

The total displacement of each vertex in the mesh can be calculated directly from the equation of motion with all forces acting on individual elements on the surface (see Fig.~\ref{fig:forces}).
The following equations are solved for each vertex on the surface of the droplet model:
\begin{equation}
m_i \frac{d^2 \vec{r}_i}{dt^2}=\vec{P}_i(t)+\sum_{j\in \mathcal{N}(i)} \left[\vec{S}_{ij}(t)+\vec{D}_{ij}(t)\right],
\end{equation}
where
\begin{equation}
    \vec{P}_i(t)=k_p \frac{V_0-V(t)}{V_0} \vec{g}^i,
\end{equation}
is a force resulting from the equation of state for pressure, as described above. Surface interactions consists of elastic and damping, where
\begin{equation}  
\vec{S}_{ij}(t)=k_s\left(L_{ij}(t)-L^{ij}_0\right)\vec{e}^{ij},\quad \vec{e}^{ij}=\frac{\vec{x}^j-\vec{x}^i}{|\vec{x}^j-\vec{x}^i|},
\end {equation}
is the elastic force of the bonds at the surface, and
 \begin{equation}
    \vec{D}_{ij}(t)=-k_d \left [ \left(\vec{v}^i(t)-\vec{v}^j(t)\right)\cdot \vec{e}^{ij} \right ]\vec{e}^{ij},
\end{equation}
is the damping of their motion resulting from differences in velocity between connected points.

We integrate the vertex equations using a Verlet-based scheme. The time step must be sufficiently small to resolve the fastest dynamics of the mesh. This restriction becomes more severe for large values of $k_s$ and $k_p$, which increase the stiffness of the discrete system. The oscillation simulations reported here used time steps of order $10^{-8}\,\mathrm{s}$. 

\section{Results and Discussion}

\subsection{Laplace's law}
One of the fundamental laws governing the behavior of a single droplet under equilibrium conditions is the Laplace’s law, which states that the pressure difference across a curved surface is proportional to the surface tension and the curvature of that surface, means that:
\begin{equation}
    p=\sigma\left(\frac{1}{R_1}+\frac{1}{R_2}\right).
\end{equation}
We will carry out analysis of this law on spherical droplets in equilibrium, thus we assume  $R_1=R_2$ and simplify it to:
\begin{equation}\label{eq:laplace}
    p=\frac{2\sigma}{R}.
\end{equation}
In order to verify Laplace’s law\cite{fakhari2009}, we have carried out a series of numerical experiments, involving the generation of a droplet, waiting for its stabilization. We did that for various pressures (differing by orders of magnitude) from $10^6 Pa\leq k_p\leq 10^ {16} Pa$. We have also tested various geometry subdivision levels from $0\leq n\leq 6$. For each configuration, the input to the model was the surface tension constant $\sigma$. To determine the relationship between pressure $p$ and radius $R$, and verify Eq.~\ref{eq:laplace}, we have carried a few independent simulations. Then, after equilibrating, we computed $R$ by taking equivalent sphere volume from which the radius was directly calculated.

The simulation ended upon reaching stability, which was defined as the moment, when the difference between the maximum and minimum measured radii was less than $0.01\%$ over the measurement window, e.g. $1\ \text{ms}$. The dimensions of the measurement window were adjusted empirically for different pressure coefficients.
\begin{figure}[!h]
    \centering
\includegraphics[width=0.9\linewidth]{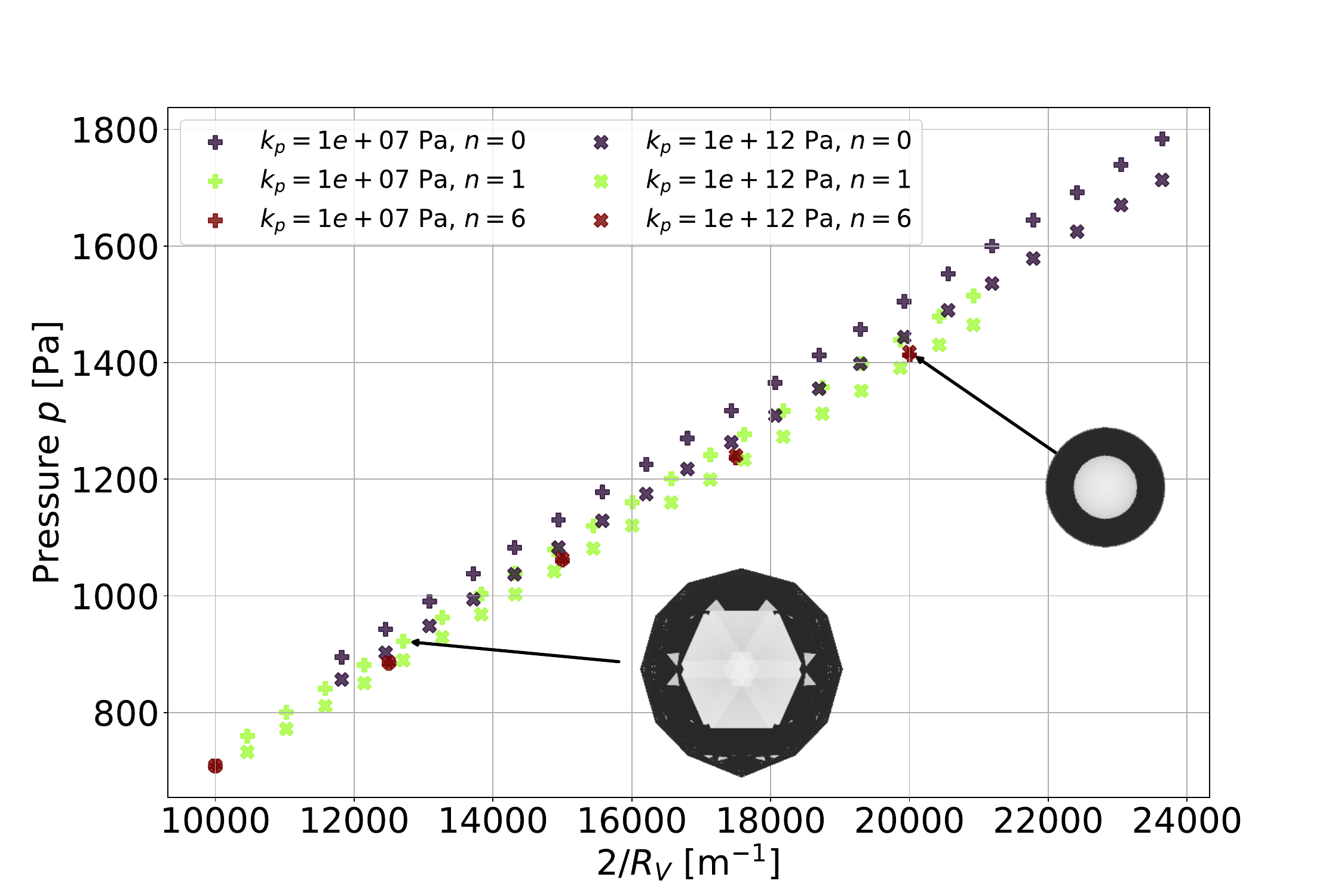}
    \caption{Verification of Laplace’s law obtained by measuring the ratio of pressure to the inverse of the radius for liquid droplets with specified characteristics ($\sigma=0.072$; $p=10^{7},10^{12}$).}  
\label{laplaceData}
\end{figure}

In the Fig.~\ref{laplaceData}, we present the results for four example combinations of pressure and degree of partitioning. It can be seen that the relationships are linear, and the Laplace’s law is satisfied. Secondly, the degree of division is primarily responsible for the surface tension obtained, as for different pressures but the same $n=6$, the results are collinear.

\begin{figure}[!h]  
\centering
    \includegraphics[width=0.9\linewidth]{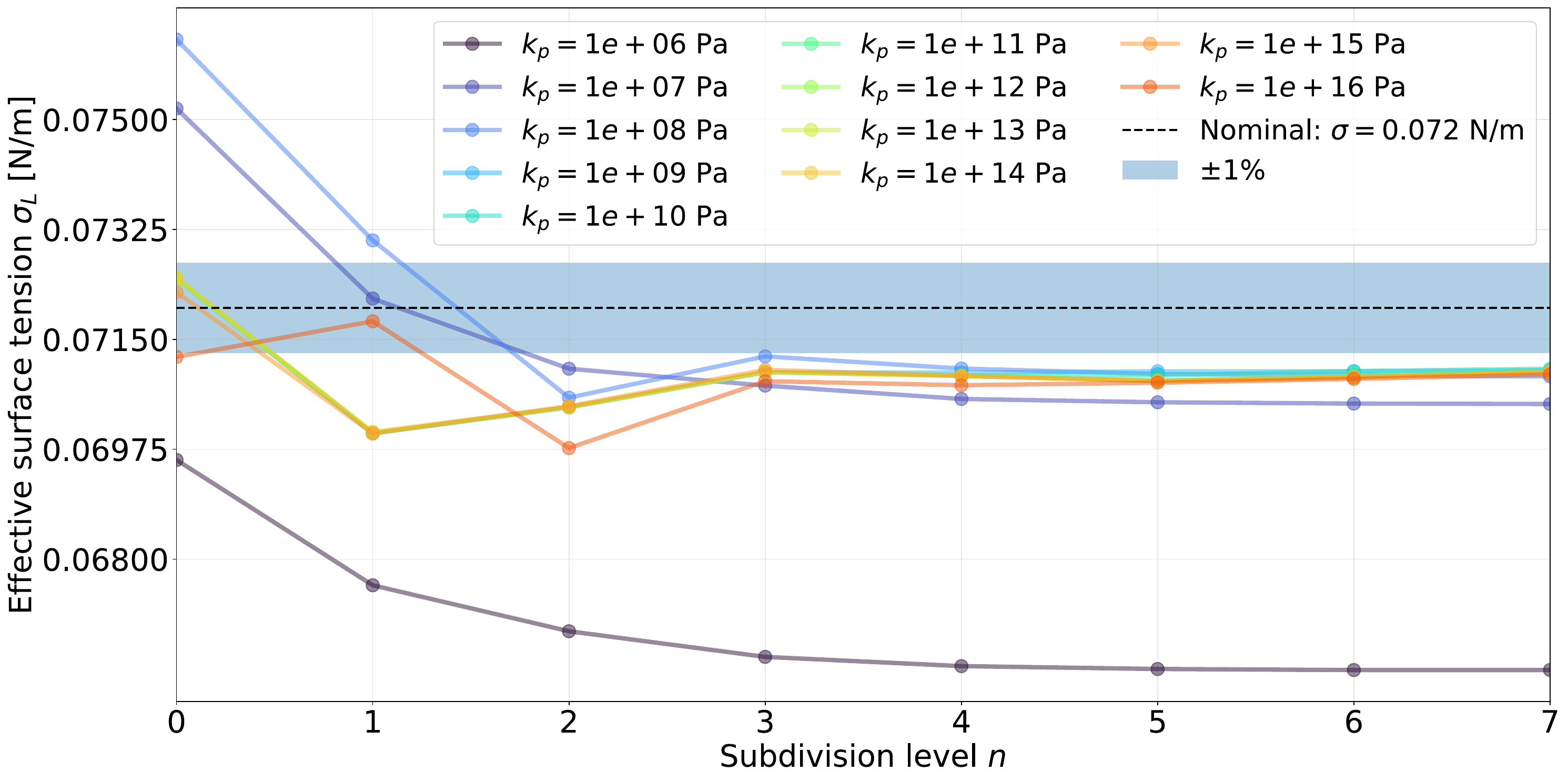}
    \caption{Convergence of the measured values of $\sigma$ as the degree of separation and pressure increase. Results of numerical fitting with least squares error of the relation Eq.~\ref{eq:laplace} to our numerical results. Colors correspond to different pressure values, and the horizontal axis represents the mesh resolution.}
\label{sigmas}
\end{figure}

In Fig.~\ref{sigmas} we aggregate the slopes of linear relationships (surface tensions), such as those shown in Fig.~\ref{laplaceData}. We carried out measurements for various combinations of $p$ and $n$, and found that the Laplace Law is always fulfulled and the accuracy of $\sigma$ prediction is acceptable in the range slightly above $\pm 1\%$. The model exhibits convergence with the mesh complexity. 
The larger discrepancy at $k_p=10^6\,\mathrm{Pa}$ may partly reflect volume changes and the associated change in spring tension.

We have also noticed a systematic bias in the model, manifested in $\sigma$ decrease as compared to values inserted as a model parameter. The cause of this requires further investigation, but one possible reason is the initial shortening of the lengths of the resting edges by a factor of $\gamma$ which makes the droplet slightly smaller.

\subsection{Droplet oscillations}

The drop subjected to the surface deformation  is removed from its equilibrium. Thus, the elastic forces resulting from surface tension and internal pressure, cause the drop to undergo natural oscillations. For viscous fluid, the oscillation energy is gradually dissipated, resulting in the decay of the oscillation amplitude \cite{kowalewski1991}. In accordance with the properties first derived by Rayleigh \cite{Rayleigh1987} for the undamped case, and subsequently generalized to the damped case by Lamb \cite{Lamb_1995}, the frequency of the $n$th mode of oscillation of a spherical drop of a non-viscous liquid is given by the following equation:
\begin{equation}
    f_n=\frac{1}{2\pi}\sqrt{n(n-1)(n+2)\frac{\sigma}{\rho R^3}},
\end{equation}
where $\sigma$ is the surface tension, $\rho$ is the density of the liquid, and $R$ is the radius of the droplet. For a viscous liquid, the frequency is further modified by the decay time $\tau_n$ \cite{Lamb_1995, kowalewski1991}:
\begin{equation}
        f_n^*=f_n\sqrt{1-(2\pi f_n\tau_n)^{-2}},
    \label{eq:freq}
\end{equation}
where the decay time $\tau_n$ is defined as follows, indirectly via the viscosity $\mu$
\begin{equation}
    \tau_n=\frac{\rho R_0^2}{\mu(n-1)(2n+1)},
\end{equation}
and its value represents the exponent of the exponential function that is the envelope of the oscillations
\begin {equation}
    \pm A_0 e^{-\tau^{-1} t}.
\end{equation}
We examined the validity of the model according to the above Rayleigh–Lamb’s law. For that, we have performed an analysis of the free oscillation of a drop, similar to the experiment carried out experimentally \cite{kowalewski1991}. We are interested if the system returns to its equilibrium configuration after a disturbance, and whether the dominant oscillation frequencies correspond to the modes predicted by the Rayleigh–Lamb theory expressed with Eq. \ref{eq:freq}. 

\begin{figure}[!h]
\centering
\includegraphics[width=0.48\linewidth]{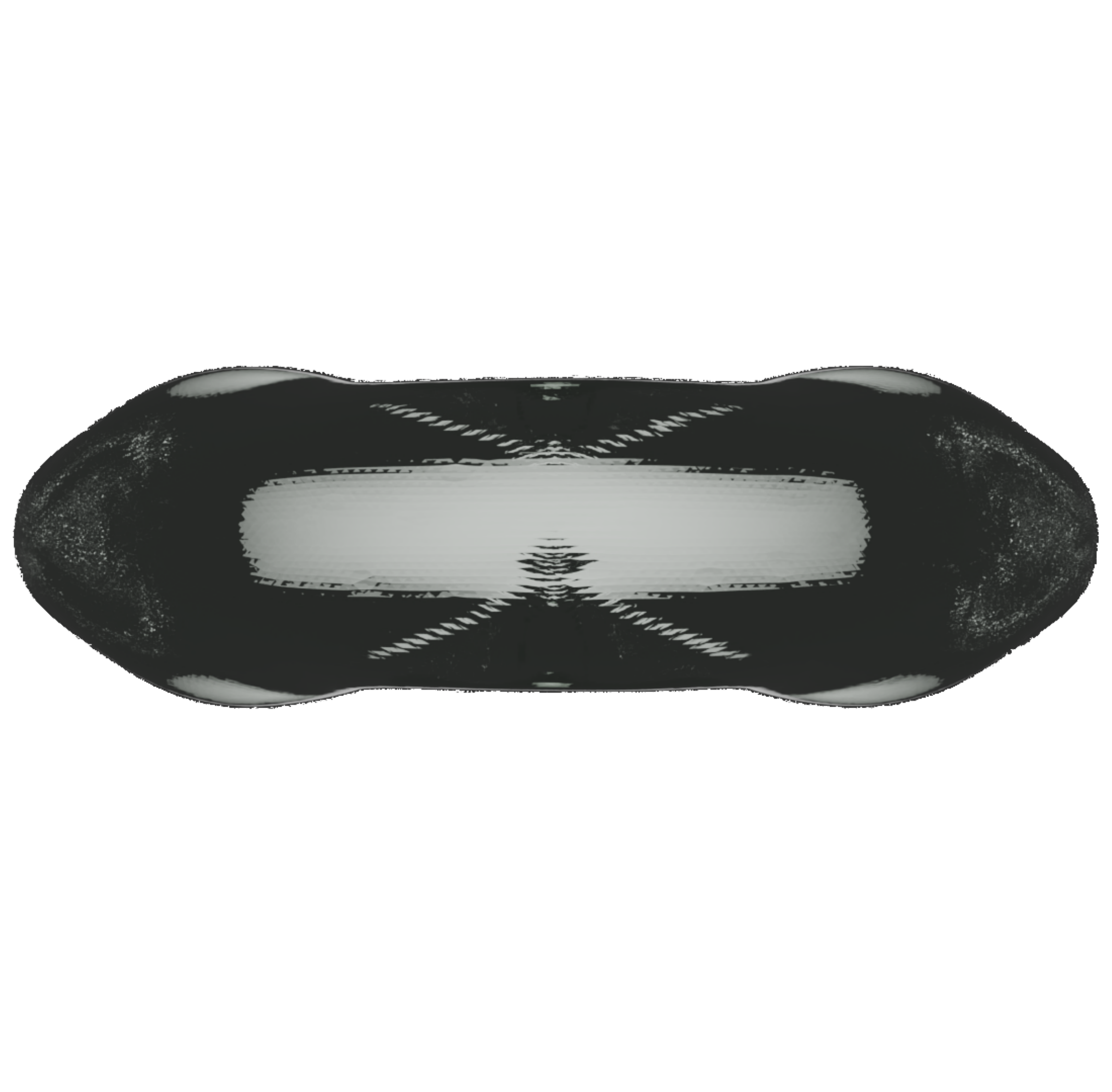}
\includegraphics[width=0.48\linewidth]{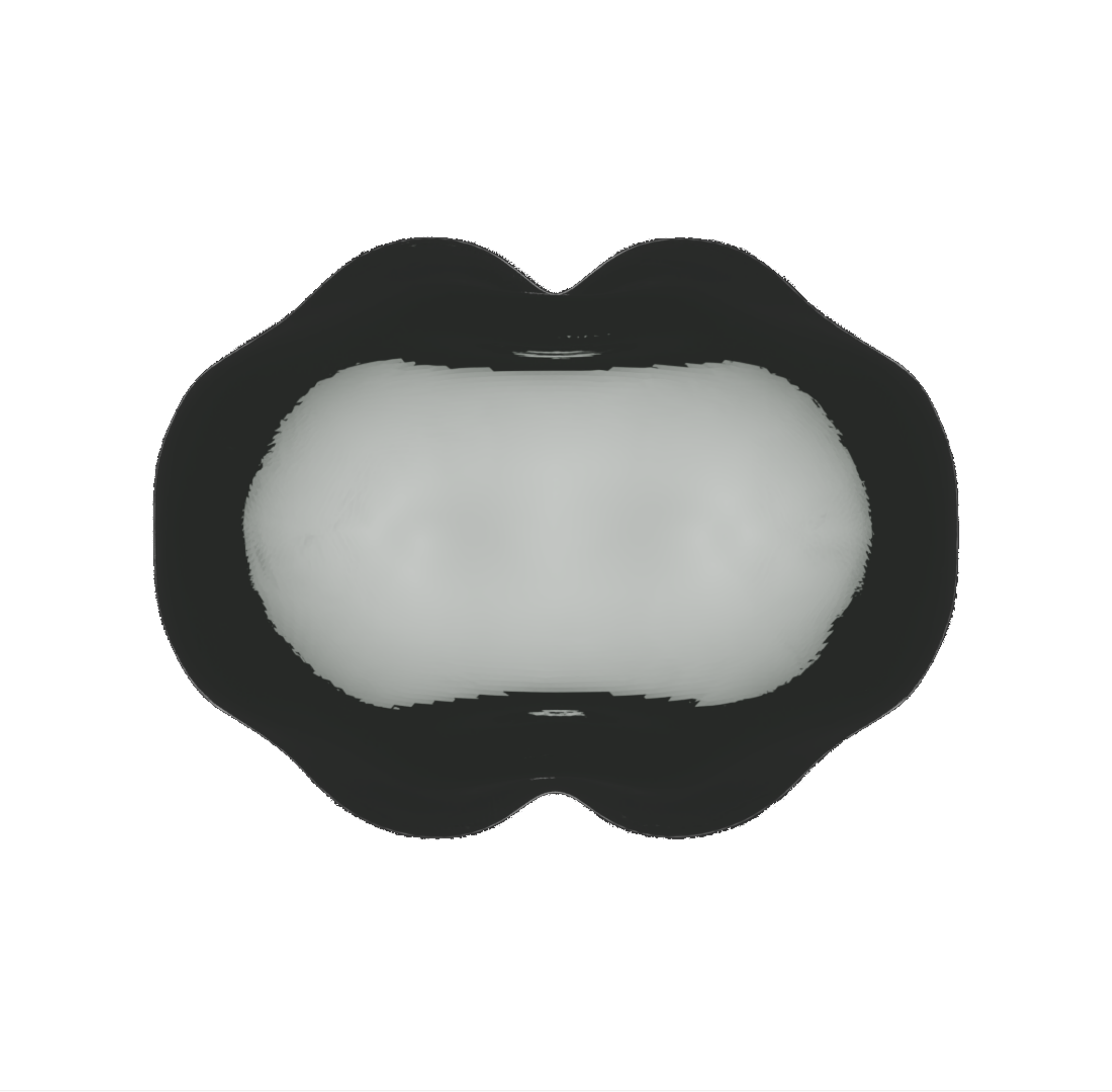}
\includegraphics[width=0.48\linewidth]{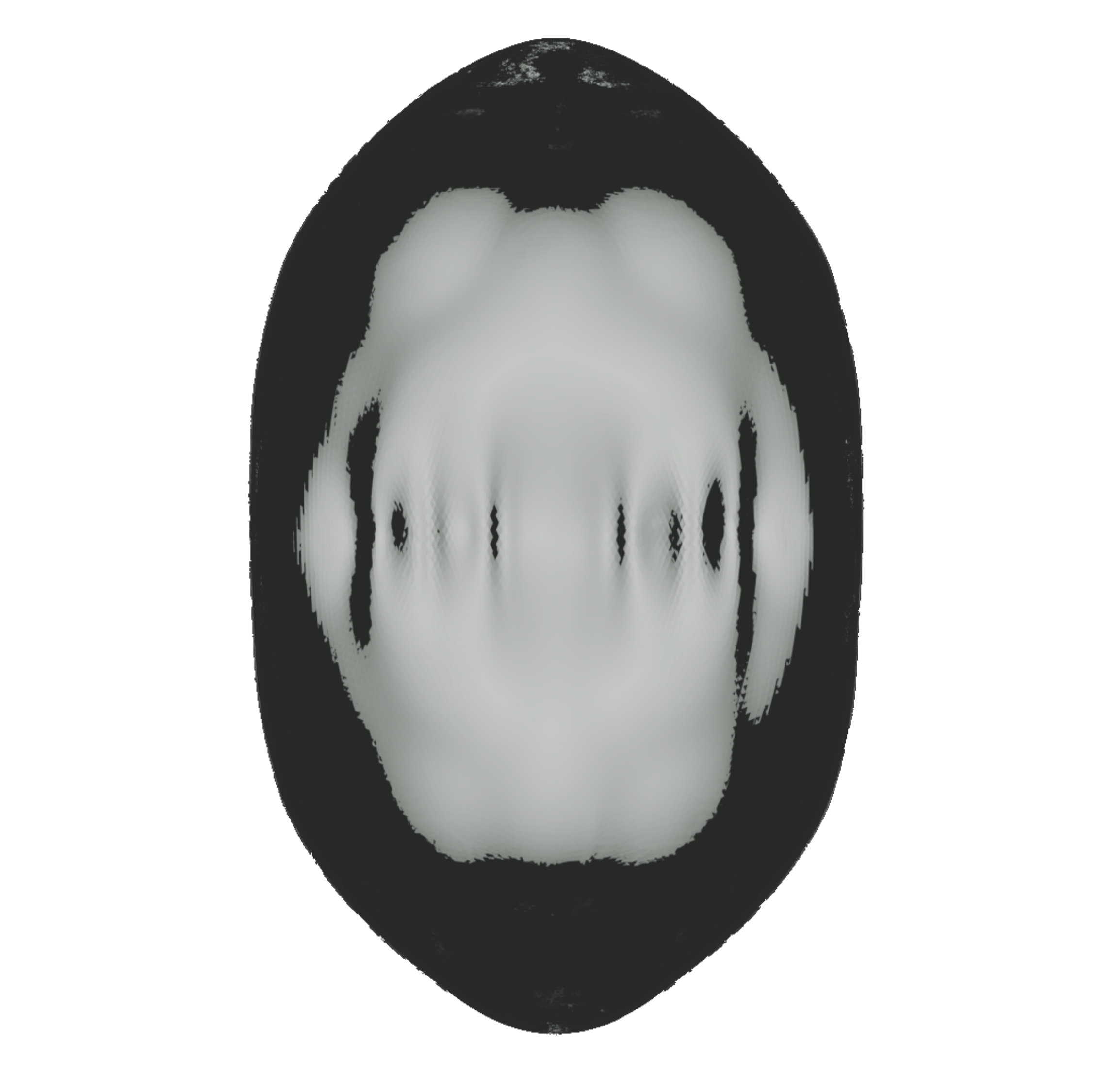}
\includegraphics[width=0.48\linewidth]{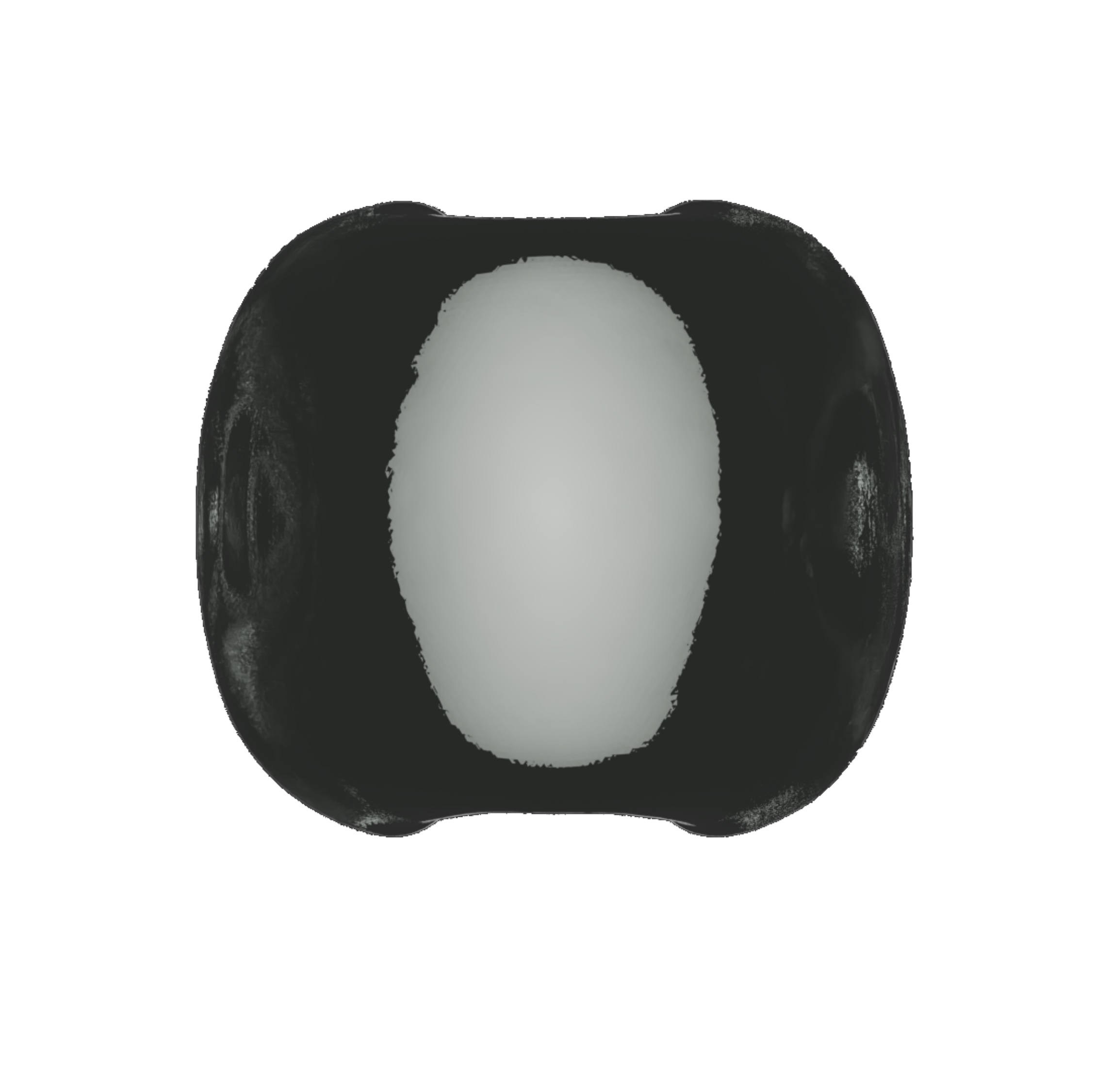}
\includegraphics[width=0.48\linewidth]{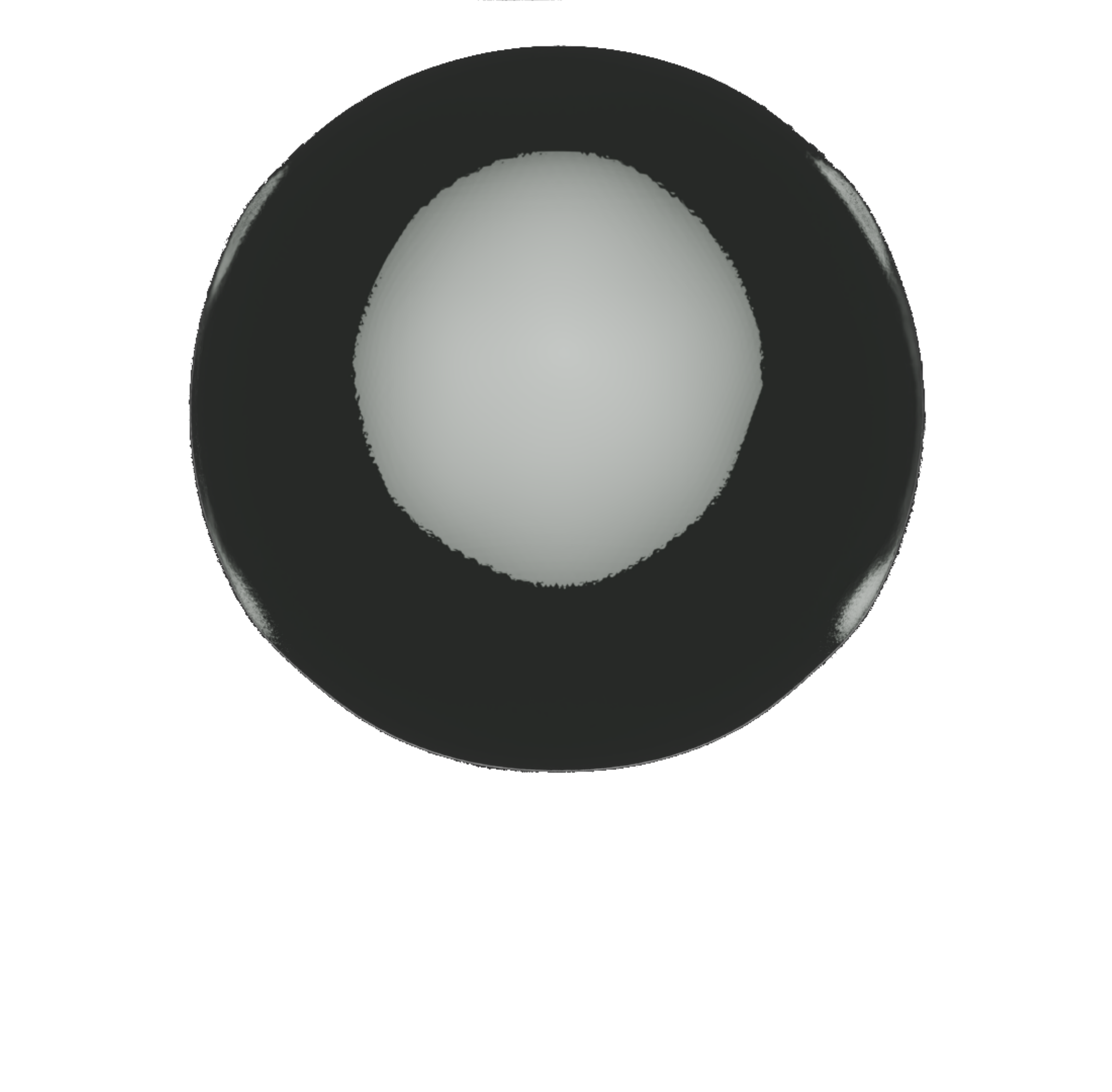}
\caption{Visualizations of an oscillating drop at various points in time (see text description for details on visualization).}
\label{fig:oscillation-renders}
\end{figure}

In the Fig.~\ref{fig:oscillation-renders}, we present an example of the evolution of a droplet’s shape after it has been disturbed from its equilibrium state (see similar experimental setup in \cite{kowalewski1991}). The excitation method used for the purposes of this simulation involved imparting opposite axial velocities to the upper and lower halves of the droplet. Alternating deformations are visible, elongating and flattening the droplet relative to the excitation axis. This behavior corresponds qualitatively to what is expected for low oscillatory modes, where the droplet does not move forward as a whole, but changes shape around the equilibrium position. Localized bulges characteristic of higher modes can also be observed. Over time, the amplitude of the deformation decreases due to the edge damping.

Next, to target a selected deformation mode in simulations
we applied an artificial excitation of vibrations via an additional force with a modal profile specified by Legendre polynomials. Within the specified time window, an additional radial force acted on all vertices
\begin{equation}
    \vec{F}^i_{le}=m_i \omega^2 A \sin(\omega t)
    \left(q^i_l\hat{\vec{r}}_i-\frac{\sum_j m_j q^j_l\hat{\vec{r}}_j}{\sum_j m_j}\right),  
\label{eq:excitation}
\end{equation}
where
\begin{equation}
    q^i_l=P_l(\cos\theta_i)-\frac{\sum_j m_jP_l(\cos\theta_j)}{\sum_j m_j}.
\end{equation}
In the above equations, $m_i$ denotes the mass assigned to the $i$-th vertex, $\omega=2\pi f_e$ is the circular frequency of the excitation, $A$ is the amplitude of deformation, $\hat{\vec{r}}_i$ is the radial unit vector, and $P_l$ is a Legendre polynomial of degree $l$. The angle $\theta_i$ is measured relative to the excitation axis. The first correction in the definition of $q_i$, by subtracting the weighted average, removes the mean component of the modal profile. This is important because, in a first approximation, pure shape vibrations should not alter the mean radius of the droplet. The second correction, in the expression for the force, removes the resultant acceleration of the center of mass. As a result, the excitation does not impart translational motion to the droplet, and energy is primarily introduced into surface deformation.

Once the excitation window had been passed, the droplet oscillated freely. We carried out further analysis based on the shape changes recorded at successive simulation steps, analogous to the procedure used by Becker \cite{kowalewski1991}. For each step we determined the radial deformations and projected them onto the modal components. For each vertex $w_i$, we determined its radius, namely $r_i=|\vec{x}_i|$ and the cosine of the angle between the main axis of oscillations and vector from the center of mass of the droplet to the point on the surface $cos(\theta_i)=\frac{z_i}{r_i}$, where $z_i$ is the vertex’s coordinate on the vibration axis. Then, we calculated the equivalent radius from the volume $V$
\begin{equation}
    R_0=\left(\frac{3V}{4\pi}\right)^{\frac{1}{3}}
\end{equation}
and fitted the model:
\begin{equation}
\resizebox{0.90\columnwidth}{!}{$\displaystyle 
    \frac{r_i}{R_0}=\delta+a_2P_2(\cos \theta_i)+a_3P_3(\cos \theta_i)+\ldots+a_{l_{max}}P_{l_{max}}(\cos \theta_i)
$}
\label{eq:ampFit}
\end{equation}
simultaneously for all vertices at a given time step. 
Exciting a selected mode does not guarantee that other modes remain unexcited. Thus, this decomposition allows us to track the amplitudes of different shape modes, but does not directly measure their energies. 

Next, we have carried out a frequency analysis on the time histories corresponding to the individual modes. The input signal was the amplitude of the radial deformation associated with a given mode $l$, determined in accordance with (\ref{eq:ampFit}). After discarding the initial section in which the excitation was applied, we analyzed the free vibrations of the droplet. We determined the dominant frequency by fitting a function adopted from Becker\cite{kowalewski1991}, namely:
\begin{equation}
\begin{aligned}
a_l(t)={}&A_l(t)\sin\Bigl\{2\pi f_l\\
&\quad{}\times\Bigl[
\sqrt{1-(2\pi f_l\tau_l)^{-2}}
+\alpha_l A_l^2(t)
\Bigr]t\\
&\quad{}+\phi_l\Bigr\}
+\beta_l A_l^2(t),
\end{aligned}
\label{eq:becker}
\end{equation}
where $a_l(t)$ are amplitudes of given mode $l$ and 
\begin{equation}
    A_l(t)=A_{0l}\exp(-t/\tau_l),
\end{equation}
where $f_l$ is the undamped frequency parameter in Hz, and $\tau_l$ is the amplitude decay time. 

\begin{figure}[!h]
\centering
\includegraphics[width=0.99\linewidth]{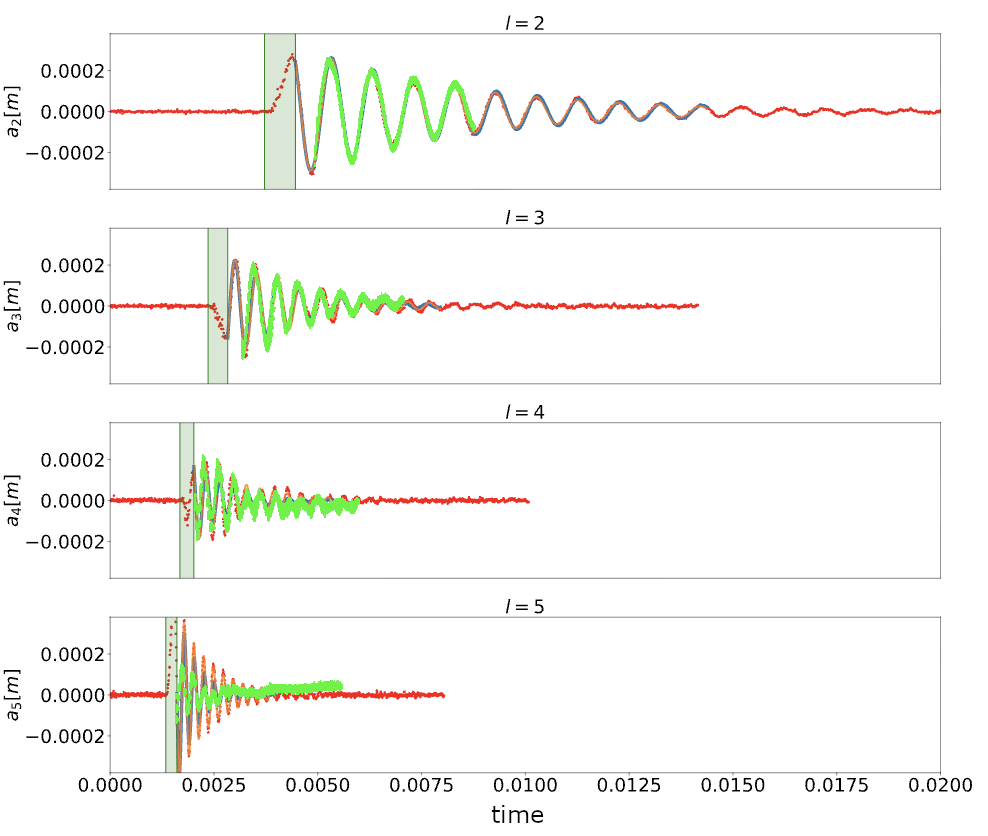}
\caption{The four graphs above show the vibrations of the individual modes of a single drop of ethanol, obtained from a single simulation. The drop was excited by a force which is a superposition of the forces $\vec{F}_e$ from equation (\ref{eq:excitation}). The red points represent the amplitudes $a_l$ of the individual polynomials $P_l$, calculated in accordance with (\ref{eq:ampFit}). The green area denotes the period during which the droplet was excited; this period followed the initial stabilisation of the droplet. The orange curve represents the fit to equation (\ref{eq:becker}), whilst the blue curve express the Rayleigh–Lamb theory. Green thick lines are rescaled and translated results from equivalent experiment performed in \cite{kowalewski1991}.
\label{fig:single-droplet}}
\end{figure}

Fig.~\ref{fig:single-droplet} show the results obtained for the model supplemented with properties of ethanol droplets, a radius of $r=177\mu m$, a surface tension of $\sigma=0.022 \frac{N}{m}$ and a viscosity of $\mu=1.2 mPa\cdot s$. The simulations were carried out on a mesh with a refinement level of $n=6$ containing $40,962$ vertices (the code is available, see \cite{kaczmarczyk2026}). 
The lowest non-trivial modes of surface deformation: $l=2$, $l=3$, $l=4$ and $l=5$ were analyzed. Modes $l=0$ would be the volume change, $l=1$ would correspond to a shift in the centre of mass, thus they were not considered in oscillation study. 

To match the theoretical oscillation frequencies, we rescaled the time axis of the simulation results. The required correction depends on the mode number. For the modes studied here, we used the empirical expression:
\begin{equation}
\kappa(l)=\frac{e}{2^{l-2}}+1,  
\end{equation}
The resulting agreement relies on empirical calibration and does not establish the predictive accuracy of the uncorrected model. The need for a mode-dependent correction may reflect differences in modal inertia and restoring stiffness between a real droplet and its spring-mass surface approximation. A physical derivation of the empirical expression for $\kappa(l)$ remains an open problem.

Figure~\ref{fig:single-droplet} provides a qualitative comparison of selected modal oscillations after empirical time rescaling. The observed agreement does not establish the predictive accuracy of the uncalibrated model. Discrepancies for higher modes remain unresolved, and frequency and decay-rate errors are not systematically assessed across mesh resolutions in the present study.

\section{Conclusions}

The proposed model provides a simple and computationally convenient description of a droplet as an elastic surface with a volume constrained by the equation of state. Its greatest advantage is its simplicity both in terms of physics and implementation. 
The prescribed total mass is conserved by construction of our model. The surface representation avoids a bulk-droplet discretization and, thus, does not resolve internal or external flow. Multiphase lattice Boltzmann methods, such as \cite{Lauricella2025ThreadSafe, wang2022unified}, retain these hydrodynamic effects. Energy-transfer mechanisms studied in bubble-laden turbulence\cite{Montessori2026Kolmogorov,Montessori2026BeyondCapillarity} also lie outside the present model. Our results therefore concern selected, empirically calibrated shape oscillations of isolated droplets. Our model, by definition and construction, conserves mass and maintains a sharp, explicitly represented interface. No computational advantage over multiphase solvers at matched physical accuracy has been demonstrated.

From the physics point of view, we have simplified the phenomena of droplet dynamics into physics of elastic membrane neglecting the fluid dynamics inside. Such simplification leads to a model that can be relatively easy to implement and well designed for control. We analyzed and interpreted the range of the agreement with two classical physical laws related to droplets: the Laplace's Law of static droplet deformation and the Rayleigh-Lamb law in droplet oscillations. We show the limits at which our the model reproduces both phenomena. Further development of the model should focus on calibration with experimental physical parameters, investigation of various surface energy models, and a more extensive comparison with experimental results including analysis of the scaling sequence found by us in comparison to \cite{kowalewski1991}. 

We believe, that our model of a fully controllable, and by definition diffusion-less interface droplet, opens a new perspectives on modeling various physical phenomena, where surface tension is a dominant force and control is the key factor in shaping up numerical experiments. These include not only phenomena of the extrusion of droplets in channels \cite{Zadeh24}, oil extraction by squeezing droplets using vibration \cite{Li05}, the behavior of droplets in so-called pilot wave systems \cite{Evans26}, and fundamental phenomena concerning the behavior of droplets on vibrating surfaces \cite{Molefe25} are potential, exemplary candidates for further research.

\section{Data availability}
The full code and configurations for the model and individual numerical experiments performed in this paper, allowing to reproduce the results, can be found in the repository \cite{kaczmarczyk2026}.

\section{Acknowledgments}
We are very grateful to Dawid Strzelczyk, Michał Bogdan,  Filip Optołowicz and Maciej Marek for their help and for discussing the model developed at the early stage of its development. We are also grateful for comments and motivation given by Zbigniew Koza. M. Matyka thanks Mark Ollila for motivation and support at the early stage of the soft body model development at Linköping University.
M. Matyka acknowledges the financial support from the Slovenian Research And Innovation Agency (ARIS) research core funding No.\ P2-0095.
\section{Author declarations}
\subsection*{Conflict of interest}
The authors have no conflicts to disclose.

\subsection*{Author contributions}
\textbf{Szymon Kaczmarczyk:} Conceptualization; Software; Investigation; Formal analysis; Visualization; Writing -- original draft.

\textbf{Maciej Matyka:} Conceptualization; Formal analysis; Supervision; Writing -- review \& editing.

\bibliographystyle{unsrt}

\end{document}